\documentclass[a4paper,11pt]{article}
\pdfoutput=1
\usepackage{jheppub}
\usepackage{epsfig}
\usepackage{caption}
\usepackage{yfonts}
\usepackage{subcaption}
\usepackage{color,soul}
\usepackage{slashed}
\usepackage{float}
\usepackage{amsfonts}
\usepackage{url}
\usepackage{accents}
\usepackage{bbm,multicol}
\usepackage{lipsum}
\usepackage{mathtools}
\usepackage{physics}
\usepackage{enumitem}
\usepackage{array}
\usepackage{multirow}
\usepackage{booktabs}
\usepackage{makecell}
\newcommand{\arxivlink}[1]{\mbox{\href{https://arxiv.org/abs/#1}{arXiv:#1}}}

\usepackage[normalem]{ulem}

\hypersetup{
  unicode=false,          % non-Latin characters in Acrobat's bookmarks
 pdftoolbar=true,        % show Acrobat's toolbar?
 pdfmenubar=true,        % show Acrobat's menu?
 pdffitwindow=true,     % window fit to page when opened
 pdfstartview={FitH},    % fits the width of the page to the window
 pdftitle={An upper bound on soft gravitational wave emission from the early Universe thermal plasma},
 pdfauthor={Satyanarayan Mukhopadhyay},
 pdfsubject={Soft graviton emission from two-particle scattering in the early Universe},   % subject of the document
 pdfnewwindow=true,      % links in new window
 pdfcreator={LaTeX with jheppub},
 colorlinks=true,       % false: boxed links; true: colored links
 linkcolor=red,          % color of internal links
 citecolor=blue,        % color of links to bibliography
 filecolor=black,      % color of file links
 urlcolor=blue,           % color of external links
  }

\title{An upper bound on soft gravitational wave emission from the early Universe thermal plasma}
\author{Satyanarayan Mukhopadhyay}
\affiliation{School of Physical Sciences, Indian Association for the Cultivation of Science (IACS), 2A and 2B Raja S.C. Mullick Road, Kolkata 700 032.}
\emailAdd{tpsnm@iacs.res.in}

\notoc
\compress
\makeatletter
\let\@fpheader\@empty
\makeatother

\abstract{There has been significant progress in the computation of the cosmic gravitational wave background (CGWB) emitted by the standard model (SM) plasma.
For every additional degree of freedom beyond the SM undergoing scatterings in the early Universe thermal bath, we obtain an upper bound on the soft gravitational radiation contribution to the CGWB. This follows from the application of the universal leading soft graviton theorem by Weinberg, in conjunction with the general upper bound on the corresponding hard process $S$-matrix elements from partial wave unitarity. Taking an example of high energy elastic scattering between a scalar particle pair, we apply this bound to estimate the upper envelope of its soft contribution to the CGWB, along with 
its spectral features and implications for the so-called $N_{\rm eff}$ parameter.}

\begin{document}
\maketitle
\raggedbottom

\section{Introduction}
\label{sec:intro}

In a pioneering study, Weinberg estimated the gravitational wave (GW) power emitted in elastic Coulomb collisions of electrons with protons and with other electrons in the Sun~\cite{Weinberg65,Sun}.
Over the last decade, there has also been significant progress in the computation of the cosmic gravitational wave background (CGWB) emitted by the Standard Model (SM) plasma~\cite{GL,GJLZ,Thermometer,GSS,GLSS}.
Among beyond standard model processes, graviton bremsstrahlung has been studied in inflaton decays during reheating and in the decays of heavy right-handed neutrinos during leptogenesis~\cite{NakayamaTang,HuangYin,GSW,BBXZ,BBXZmonomial,BCMX,Tokareva,DKMS,DS,MNS}.
However, unlike for the standard model processes, the interaction rates, and therefore the radiated energy in gravitons, now become model dependent.

In this paper we try to address the following question: independent of the detailed unknown microphysics of the BSM collision processes, can we predict some universal features of the CGWB spectrum emitted from them?
The answer to this question lies in the leading soft graviton theorem of Weinberg~\cite{Weinberg64,Weinberg65}, which says that the matrix element for graviton emission in a hard process factorises in the limit $\omega\to0$ as
\begin{equation}
 \mathcal M_{{\rm hard}+g}(\{p_a\},q,\lambda)
 =S^{(0)}(\{p_a\},q,\lambda)\,\mathcal M_{\rm hard}(\{p_a\})
 +O(\omega^0).
 \label{eq:theorem}
\end{equation}
Here $\mathcal M_{\rm hard}(\{p_a\})$ is the matrix element for the hard process in the absence of graviton emission.
The corresponding matrix element for emission of a graviton of four-momentum $q^\mu=\omega(1,\hat q)$ and helicity $\lambda=\pm2$ is $\mathcal M_{{\rm hard}+g}(\{p_a\},q,\lambda)$.
Here $\omega$ is the graviton energy and $\hat q$ is a unit vector along its momentum.
In the subsequent discussion, we consider scalar particles of masses $m_a$ and four-momenta $p_a$, although the soft graviton theorem itself applies for radiation from particles of any spin.
We adopt the metric signature $(+,-,-,-)$.
With $\kappa=\sqrt{32\pi G}$, where $G$ is Newton's constant, the leading soft factor is
\begin{equation}
 S^{(0)}(\{p_a\},q,\lambda)=\frac{\kappa}{2}\sum_a\eta_a
 \frac{p_a^\mu p_a^\nu\,\epsilon_{\mu\nu}^{(\lambda)*}(q)}{p_a\cdot q}.
 \label{eq:softfactor}
\end{equation}
Here $\epsilon_{\mu\nu}^{(\lambda)}(q)$ is the graviton polarisation tensor, normalised such that $\epsilon_{\mu\nu}^{(\lambda)*}(q)\,\epsilon^{(\lambda')\mu\nu}(q)=\delta_{\lambda\lambda'}$.
The sum runs over all external particles of the hard process, with $\eta_a=+1$ for outgoing particles and $\eta_a=-1$ for incoming particles.

Summing over the physical graviton polarisations and integrating over the direction of graviton emission, one further finds~\cite{Weinberg65}
\begin{equation}
 \omega\frac{d\sigma_{\rm rad}}{d\omega}
 \simeq\int B(\{p_a\})\,d\sigma_{\rm hard}.
 \label{eq:softgeneral}
\end{equation}
Here $d\sigma_{\rm hard}$ is the differential cross section for the hard process and $d\sigma_{\rm rad}/d\omega$ is the cross section for graviton emission per unit graviton energy.
We retain only the leading soft term throughout.
For fixed hard momenta, the energy radiated per unit frequency is given by the soft factor
\begin{equation}
 B(\{p_a\})=\frac{G}{\pi}
 \sum_{a,b}\eta_a\eta_b\,m_a m_b\,f(\beta_{ab}),
 \label{eq:Bgeneral}
\end{equation}
where
\begin{equation}
 f(\beta)=\frac{1+\beta^2}{2\beta(1-\beta^2)^{1/2}}
 \ln\left(\frac{1+\beta}{1-\beta}\right).
 \label{eq:f}
\end{equation}
Here $\beta_{ab}$ is the speed of particle $a$ in the rest frame of particle $b$,
\begin{equation}
 \beta_{ab}=\left(1-\frac{m_a^2m_b^2}{(p_a\cdot p_b)^2}\right)^{1/2}.
 \label{eq:beta}
\end{equation}
The sum in $B$ runs over all ordered pairs of external particles, with $f(0)=1$ for $a=b$.
The remaining integration in the radiative cross section is over the final state of the hard process.

In the original solar computation, Weinberg used the soft theorem to estimate the GW power in the non-relativistic limit appropriate for solar temperatures.
In this limit, for $2\to2$ elastic scattering, the soft factor simplifies to
\begin{equation}
 B=\frac{8G}{5\pi}\,\mu^2 v^4\sin^2\theta_c,
 \label{eq:Bnr}
\end{equation}
where $\mu$ is the reduced mass, $v=|\vec v_1-\vec v_2|$ the relative speed of the incident particles and $\theta_c$ the scattering angle in the centre-of-mass (CM) frame.
We see that the soft gravitational radiation probability vanishes for forward and backward elastic scatterings and is maximised at $\theta_c=\pi/2$.

Since we are interested in scattering processes at very high temperatures $T$ of order $10^{15}$--$10^{17}$~GeV in the early Universe, the relevant kinematic regime will be ultra-relativistic.
For example, thermal dark matter produced through chemical freeze-out can have a mass of around $100$~TeV when the annihilation rate saturates the $s$-wave unitarity bound.
For such a particle, scatterings took place in the ultra-relativistic regime for most of its thermal history.

In what follows, we discuss in Sec.~\ref{sec:unitarity} the soft radiation factor for relativistic collisions and the constraints imposed by $S$-matrix unitarity on the hard scattering matrix elements.
In Sec.~\ref{sec:cosmo}, we use these results to estimate the upper envelope of the soft contribution to the CGWB and the corresponding shift in the effective number of neutrino species, $N_{\rm eff}$, before summarising our findings in Sec.~\ref{sec:summary}.

\section{Soft emission factor in the relativistic regime and S-matrix unitarity}
\label{sec:unitarity}

For $2\to2$ elastic collisions in the ultra-relativistic regime, it is convenient to rewrite the soft factor as
\begin{equation}
 B=\frac{4Gm^2}{\pi}\left[1+F(x_s)-F(x_t)-F(x_u)\right]
 \label{eq:Bmassive}
\end{equation}
with
\begin{equation}
 x_s=\frac{p_1\cdot p_2}{m^2},\qquad
 x_t=\frac{p_1\cdot p_3}{m^2}\qquad\text{and}\qquad
 x_u=\frac{p_1\cdot p_4}{m^2},
 \label{eq:x}
\end{equation}
and
\begin{equation}
 F(x)=\frac{2x^2-1}{\sqrt{x^2-1}}\cosh^{-1}x,\qquad\text{with}\quad F(1)=1.
 \label{eq:F}
\end{equation}

Here we consider two distinguishable scalar particles of equal mass $m$.
We denote their incoming momenta by $p_1,p_2$ and their outgoing momenta by $p_3,p_4$.
With $s=(p_1+p_2)^2$, the total CM energy is $E_{\rm CM}=\sqrt{s}$ and the magnitude of either incident momentum in this frame is $k=\sqrt{s/4-m^2}$.
Taking the limit $s\gg m^2$ at a fixed scattering angle, we obtain
\begin{equation}
 B_{\rm rel}(s,c)=\frac{2Gs}{\pi}\,A(c),
 \label{eq:B}
\end{equation}
where $c=\cos\theta$. Here $\theta$ denotes the CM scattering angle between $\vec p_1$ and $\vec p_3$. The angular dependence is given by
\begin{equation}
 A(c)=2\ln 2-(1-c)\ln(1-c)-(1+c)\ln(1+c).
 \label{eq:A}
\end{equation}
This agrees with earlier results obtained in Ref.~\cite{ABV}.
As in the non-relativistic case, the radiation is maximised for $\theta=\pi/2$ and vanishes for $\theta=0$ and $\pi$.
Thus, even a large elastic cross section can give very little radiation if most of the scattering takes place through small angles.

For this elastic channel, we can write $B(\{p_a\})=B(s,c)$ and $d\sigma_{\rm hard}=d\sigma_{\rm el}$.
After integrating over the azimuth of the scattered particle, we wish to maximise
\begin{equation}
 \omega\frac{d\sigma_{\rm rad}}{d\omega}=\int_{-1}^1 dc\,B(s,c)\,\frac{d\sigma_{\rm el}}{dc}.
 \label{eq:soft}
\end{equation}
To this end, we expand the hard amplitude $\mathcal M_{\rm hard}(\{p_a\})=\mathcal M_{\rm el}(s,c)$ in partial waves, following the notation and normalisation convention of Ref.~\cite{BM},
\begin{equation}
 \mathcal M_{\rm el}(s,\cos\theta)
 =-i\,\frac{4\pi E_{\rm CM}}{k}
 \sum_\ell(2\ell+1)\left[S_{nn}(\ell,E_{\rm CM})-1\right]P_\ell(\cos\theta).
 \label{eq:amplitude}
\end{equation}
Here $n$ denotes the incident two-particle state and $S_{nn}(\ell,E_{\rm CM})$ is the elastic $S$-matrix element for orbital angular momentum $\ell$. 
The $P_\ell$ are Legendre polynomials.
Writing $S_{nn}(\ell,E_{\rm CM})-1=z_\ell$,
we then have
\begin{equation}
 \frac{d\sigma_{\rm el}}{dc}=\frac{\pi}{2k^2}
 \left|\sum_{\ell=0}^{\infty}(2\ell+1)z_\ell\,P_\ell(c)\right|^2.
 \label{eq:elastic}
\end{equation}
Unitarity of the $S$-matrix requires that for each partial wave $\ell$,
\begin{equation}
 \left|S_{nn}(\ell,E_{\rm CM})\right|\leq 1,\qquad
 \text{or equivalently}\qquad |1+z_\ell|\leq 1.
 \label{eq:disk}
\end{equation}
It follows that $|z_\ell|\leq |1+z_\ell|+1\leq 2$, with equality only for $z_\ell=-2$.

The upper bound on $\omega\,d\sigma_{\rm rad}/d\omega$ takes a particularly simple form at high energies.
Since $k^2\simeq s/4$, the factor of $s$ in the energy radiated per collision cancels the $1/s$ in the elastic cross section.
Substituting the expressions for $B_{\rm rel}(s,c)$ and $d\sigma_{\rm el}/dc$ in the angular integral, we obtain
\begin{equation}
 \omega\frac{d\sigma_{\rm rad}}{d\omega}
 =4G\int_{-1}^1 dc\,A(c)
 \left|\sum_{\ell=0}^{\ell_{\rm max}}(2\ell+1)z_\ell\,P_\ell(c)\right|^2
 \label{eq:weighted}
\end{equation}
where $\ell_{\rm max}$ is the highest partial wave retained.
Since we are considering scatterings in a thermal bath, the interactions are expected to be screened beyond the length scale of $m_D^{-1}$, where $m_D$ is the Debye mass. We then expect appreciable scatterings at impact parameters $b\lesssim m_D^{-1}$~\cite{Weinberg65,Steane}. In such cases, 
the semiclassical relation $\ell\simeq kb$ then suggests $\ell_{\rm max}\sim k/m_D$.
For $m_D$ of order $T$ and the thermal average $\langle k\rangle$ of order a few times $T$, we expect only the first few partial waves to contribute appreciably.
For illustration, we shall consider $\ell_{\rm max}=0,1,2$ in what follows.

Finally, for a given $\ell_{\rm max}$, the unitarity condition $|1+z_\ell|\leq 1$ gives the desired bound
\begin{equation}
 \omega\frac{d\sigma_{\rm rad}}{d\omega}\leq 4G\,C_{\ell_{\rm max}}
 \label{eq:bound}
\end{equation}
where
\begin{equation}
 C_{\ell_{\rm max}}=
 \max_{|1+z_\ell|\leq 1}\int_{-1}^{1} dc\,A(c)
 \left|\sum_{\ell=0}^{\ell_{\rm max}}(2\ell+1)z_\ell\,P_\ell(c)\right|^2
 .
 \label{eq:Cdef}
\end{equation}
For fixed $\ell_{\rm max}$, this bound on the leading soft radiation is universal. The coefficient $C_{\ell_{\rm max}}$ depends only on the angular weight $A(c)$ and the partial waves retained, irrespective of the interaction responsible for the scattering. Debye screening enters only in estimating $\ell_{\rm max}$.

To illustrate the maximisation procedure, let us keep the $s$-, $p$- and $d$-wave amplitudes with $\ell_{\rm max}=2$.
In the total elastic cross section, the interference terms vanish by orthogonality of the Legendre polynomials. With the weight $A(c)$, only the interference terms between waves of opposite parity necessarily vanish, since $A(c)$ is even. Using $P_0=1$, $P_1=c$, $P_2=(3c^2-1)/2$ and
\begin{equation}
 \int_{-1}^{1}dc\, A(c)\,(1,c^2,c^4)
 =\left(2,\frac49,\frac{46}{225}\right),
\end{equation}
we find
\begin{equation}
 \frac{3}{4G}\,\omega\frac{d\sigma_{\rm rad}}{d\omega}
 =6|z_0|^2+12|z_1|^2+22|z_2|^2-10\operatorname{Re}(z_0^*z_2).
 \label{eq:three}
\end{equation}

The last term illustrates the difference between maximising the elastic cross section and maximising the radiation. Since each partial wave contributes an amount proportional to $(2\ell+1)|z_\ell|^2$ to the total elastic cross section, the latter is maximised by taking $z_\ell=-2$ for each wave. With this choice, the $s$ wave contributes $24$ to the right-hand side of eq.~\eqref{eq:three}, while its interference with the $d$ wave contributes $-40$. We would thus get more radiation by omitting the $s$ wave altogether.

Since the $p$ wave does not interfere with the other two waves, we can take $z_1=-2$ throughout. For $z_2=-2$, any nonzero $s$ wave reduces the radiation, irrespective of its phase. Indeed, including the interference term, its contribution to the right-hand side of eq.~\eqref{eq:three} is $6|z_0|^2+20\operatorname{Re}z_0\leq -4|z_0|^2$ by eq.~\eqref{eq:disk}.

Could a more favourable relative phase of the $s$ and $d$ waves compensate for a reduction in the $d$-wave contribution? To compare the two effects, we use eq.~\eqref{eq:disk} again, now in the form $|z_2|^2\leq 4-|z_2+2|^2$. Completing the square in eq.~\eqref{eq:three}, we obtain
\begin{align}
 \frac{3}{4G}\,\omega\frac{d\sigma_{\rm rad}}{d\omega}
 &\leq136-4|z_0|^2-22|z_2+2|^2-10\operatorname{Re}[z_0^*(z_2+2)]\notag\\
 &=136-\left|2z_0+\frac52(z_2+2)\right|^2-\frac{63}{4}|z_2+2|^2 .
 \label{eq:maximum}
\end{align}
Thus no choice of the relative phase can make up for the loss in the $d$-wave contribution. The maximum value $136$ is attained for $z_0=0$ and $z_1=z_2=-2$. If we retain only the first one or two waves, the interference term is absent and we can maximise each contribution separately. We thus obtain
\begin{equation}
 C_0=8,\qquad C_1=24,\qquad C_2=\frac{136}{3}.
 \label{eq:C}
\end{equation}

\section{The cosmic gravitational wave background}
\label{sec:cosmo}

We now use the bound in eq.~\eqref{eq:bound} to estimate the upper envelope of the soft contribution to the CGWB from one elastic channel. We work in the Boltzmann regime and treat successive collisions as independent. The estimate also depends on how many partial waves we retain and how far in graviton energy we extrapolate the leading soft spectrum.

We take one internal state of each of the two distinguishable scalar species in thermal equilibrium at temperature $T$.  The mean energy of a relativistic boson in the bath is $\pi^4T/[30\zeta(3)]\simeq2.7T$. For our estimate, we take a representative collision with energy $3T$ per particle and opposite momenta in the plasma frame. For this head-on collision, the centre-of-mass frame coincides with the plasma frame, and we have $E_{\rm CM}\simeq6T$ and $k\simeq3T$. We use this configuration to estimate the flux and the cutoffs in place of a full thermal average.

For $m_D\sim T$, this value of $k$ gives a few partial waves according to the estimate $\ell_{\rm max}\sim k/m_D$ in Sec.~\ref{sec:unitarity}. Since screening gives no sharp cutoff, we compare the estimates for $\ell_{\rm max}=0,1,2$ using the corresponding values of $C_{\ell_{\rm max}}$ given in eq.~\eqref{eq:C}.

To decide how far to integrate the soft spectrum, we return to the solar example. Weinberg took the soft spectrum up to half the relative kinetic energy of the colliding particles in the Sun~\cite{Weinberg65}. In the non-relativistic limit, this relative kinetic energy is also the maximum energy that can be carried away by the graviton. For a relativistic collision, the maximum energy $\omega_{\rm max}$ that a graviton can carry away in the CM frame is
\begin{equation}
 \omega_{\rm max}=\frac{s-4m^2}{2\sqrt{s}} .
 \label{eq:endpoint}
\end{equation}
We take half the typical maximum graviton energy as our soft cutoff. Using the representative collision above to estimate the average gives
\begin{equation}
 \Delta(T)=\frac12\langle\omega_{\rm max}\rangle
 \simeq\left.\frac{s-4m^2}{4\sqrt{s}}\right|_{\sqrt{s}=6T}
 \simeq\frac{3T}{2}.
 \label{eq:cut}
\end{equation}
Weinberg's estimate of solar GW emission with a similar prescription for ``soft'' gravitons~\cite{Weinberg65} is an excellent approximation to the more detailed computation~\cite{Sun}. This agreement motivates us to use the soft theorem with the above cutoff to estimate part of the contribution to the CGWB from relativistic collisions.

At the other end of the spectrum, we only include modes inside the Hubble radius at the time of emission~\cite{Drewes}. Thus, at temperature $T$, we restrict the graviton energy at emission, $\omega_{\rm em}$, to the range
\begin{equation}
 H(T)<\omega_{\rm em}<\Delta(T),
 \label{eq:window}
\end{equation}
where $H$ is the Hubble rate. The horizon condition alone does not ensure that successive collisions can be treated independently. If several collisions occur during the emission of a graviton, medium effects can modify the spectrum~\cite{BGMSZ,MT}. An estimate of the lower frequency hydrodynamic contribution is also beyond the scope of this study.

To add the contributions of independent collisions, we multiply eq.~\eqref{eq:bound} by the flux per unit volume, $n_1n_2 v_{\rm M}$. For the two distinguishable species, the number densities are $n_1=n_2=\zeta(3)T^3/\pi^2$. Here $v_{\rm M}$ is the M{\o}ller velocity, which for the head-on collision considered above reduces to $v_{\rm M}=|\vec v_1-\vec v_2|=4k/\sqrt{s}\simeq 2$. We neglect the effect of Bose enhancement in the final state in this estimate. Within the frequency range in eq.~\eqref{eq:window}, we denote our upper estimate of the power per unit volume per logarithmic interval in frequency by $\mathcal P_{\rm max}(T,\omega_{\rm em})$. We thus obtain
\begin{equation}
 {\cal P}_{\rm max}(T,\omega_{\rm em})=
 4G\,C_{\ell_{\rm max}}\,n_1 n_2 v_{\rm M}\,\omega_{\rm em} .
 \label{eq:power}
\end{equation}

To add the contributions from different epochs, we must follow the redshift of the emitted radiation. A graviton observed at frequency $f_0$ at the present epoch was emitted with energy $\omega_{\rm em}=2\pi f_0 a_0/a$, where $a$ is the scale factor at emission and $a_0$ its present value. At fixed $a$ we have $d\ln\omega_{\rm em}=d\ln f_0$, so that the contribution from a time interval $dt$ is simply the power in eq.~\eqref{eq:power} multiplied by $dt$ and by the redshift factor $(a/a_0)^4$.

We take radiation domination to begin at $T_{\rm max}=T_{\rm RH}$ and assume conservation of entropy thereafter. The relations needed to carry out this sum are
\begin{equation}
 \frac{a}{a_0}=\frac{T_0}{T}\left(\frac{g_{*s,0}}{g_{*s}}\right)^{1/3},
 \qquad H^2=\frac{4\pi^3G}{45}g_*T^4 ,
 \label{eq:redshift}
\end{equation}
where $g_*$ and $g_{*s}$ count the effective degrees of freedom in energy and entropy, respectively, and the subscript $0$ denotes present values. For constant $g_{*s}$ during production, $dt=-dT/(HT)$. Our estimate of the upper envelope of the soft spectrum today is then
\begin{equation}
 \Omega_{\rm GW,0}^{\rm max}(f_0)
 =\frac{1}{\rho_{c,0}}\int_m^{T_{\rm max}}\frac{dT}{HT}
 \left(\frac{a}{a_0}\right)^4
 {\cal P}_{\rm max}\left(T,2\pi f_0\frac{a_0}{a}\right).
 \label{eq:spectrum}
\end{equation}
Here $\Omega_{\rm GW,0}(f_0)=\rho_{c,0}^{-1}d\rho_{\rm GW,0}/d\ln f_0$, $\rho_{c,0}=3H_0^2/(8\pi G)$ and $H_0=100h_0\,{\rm km\,s^{-1}\,Mpc^{-1}}$. We set the source to zero outside the interval~\eqref{eq:window} and stop the integration when the particles become non-relativistic, at $T=m$.

The two conditions in eq.~\eqref{eq:window} play different roles. The soft condition sets the highest frequency to which we can follow the spectrum. The horizon condition fixes the earliest time we include for each mode.

Consider first the upper limit on the graviton energy at emission, $\Delta(T)\simeq 3T/2$. After redshift, this energy is $(a/a_0)\Delta(T)$. Since $aT$ is constant during production, every temperature gives the same upper limit on the observed frequency. With $g_*=g_{*s}=106.75$, $g_{*s,0}=3.91$ and $T_0=2.7255$~K~\cite{PDG}, we obtain
\begin{equation}
 f_{\rm cut}=\frac{a\Delta(T)}{2\pi a_0}
 \simeq\frac{3T_0}{4\pi}\left(\frac{g_{*s,0}}{g_{*s}}\right)^{1/3}
 \simeq 28.3\,{\rm GHz}.
 \label{eq:fcut}
\end{equation}
Increasing $T_{\rm max}$ therefore leaves $f_{\rm cut}$ unchanged. For the same $g_{*s}$, the SM calculation gives a peak in $\Omega_{\rm GW,0}$ near $80$~GHz~\cite{GL,Thermometer}. The leading soft theorem alone cannot determine the spectrum between $f_{\rm cut}$ and this peak. A calculation in this range requires the amplitudes for hard graviton emission, which depend on the microscopic interactions in the plasma.

Let us now fix $f_0<f_{\rm cut}$. A mode is inside the Hubble radius at temperature $T$ if $f_0>aH/(2\pi a_0)$. Since $H\propto T^2$, this lower limit on $f_0$ decreases in proportion to $T$ as the Universe cools. Its largest value, reached at the beginning of radiation domination, is
\begin{equation}
 f_{\rm b}=\left.\frac{aH}{2\pi a_0}\right|_{T_{\rm max}}
 \simeq 26.5\,{\rm MHz}\left(\frac{T_{\rm max}}{10^{15}\,{\rm GeV}}\right).
 \label{eq:fb}
\end{equation}
The horizon condition at any later temperature is thus $f_0>f_{\rm b}\,T/T_{\rm max}$. For $f_0>f_{\rm b}$, the entire temperature range from $T_{\rm max}$ down to $m$ contributes. For $f_0<f_{\rm b}$, the mode enters the horizon later, at $T=T_{\rm max}f_0/f_{\rm b}$. Collisions after horizon entry still contribute, provided this temperature exceeds $m$. Thus $f_{\rm b}$ marks a change of slope. The spectrum extends down to $f_{\rm b}m/T_{\rm max}$, corresponding to horizon entry at $T=m$.

To see how the slope changes at the break, note that $\omega_{\rm em}\propto f_0T$ and $n_1 n_2\propto T^6$. Hence $\mathcal P_{\rm max}\propto f_0T^7$ in eq.~\eqref{eq:power}, while $(a/a_0)^4/(HT)\propto T^{-7}$ in eq.~\eqref{eq:spectrum}. The powers of $T$ cancel, so at fixed $f_0$ equal intervals in temperature contribute equally. Integrating over the allowed interval gives
\begin{equation}
 h_0^2\Omega_{\rm GW,0}^{\rm max}(f_0)
 =3.886\times10^{-28}\,C_{\ell_{\rm max}}\,
 \frac{f_0}{f_{\rm cut}}\frac{T_{\rm max}}{\rm GeV}
 \begin{cases}
  \dfrac{f_0}{f_{\rm b}}-\dfrac{m}{T_{\rm max}}, &
  \dfrac{m}{T_{\rm max}} f_{\rm b}<f_0<f_{\rm b},\\[5pt]
  1-\dfrac{m}{T_{\rm max}}, & f_{\rm b}\leq f_0<f_{\rm cut}.
 \end{cases}
 \label{eq:result}
\end{equation}

\begin{figure}[htbp]
\centering
\includegraphics[width=\linewidth]{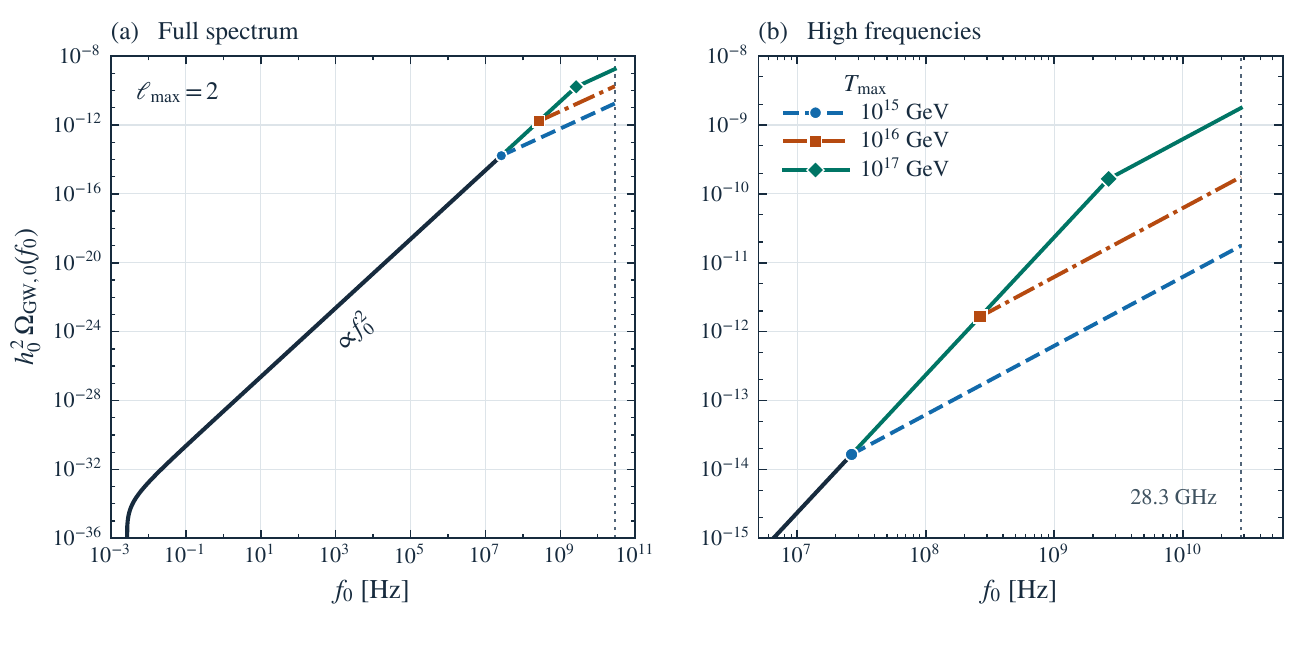}
\caption{Estimated upper envelope of the soft spectrum from one elastic channel in the independent-collision approximation for $m=10^5$~GeV and $\ell_{\rm max}=2$. Panel (a) shows the full frequency range of the estimate. Panel (b) enlarges the region where the three curves separate. The circle, square and diamond mark $f_{\rm b}$ for $T_{\rm max}=10^{15},10^{16}$ and $10^{17}$~GeV, respectively. The vertical dotted line marks the common soft cutoff $f_{\rm cut}$.}
\label{fig:spectrum}
\end{figure}

Figure~\ref{fig:spectrum}(a) shows the three spectra for $m=10^5$~GeV. They coincide from the lower endpoint at $2.65$~mHz up to the first break at $26.5$~MHz.
By the time a mode in this range enters the horizon, radiation domination has begun in all three cases.
For a given $f_0$, we therefore integrate over the same temperature interval in each case, from the temperature at horizon entry down to $T=m$.
Modes of higher frequency enter the horizon earlier, at a temperature proportional to $f_0$.
When this temperature is much larger than $m$, the width of the interval is itself proportional to $f_0$.
Together with the factor of $f_0$ in the integrand, this gives the $f_0^2$ dependence of the spectrum.

Figure~\ref{fig:spectrum}(b) shows how the three curves separate as we increase $f_0$.
For $T_{\rm max}=10^{15}$~GeV, all modes above $26.5$~MHz are already inside the horizon when radiation domination begins.
Increasing $f_0$ further can no longer extend the temperature interval, which now runs from $10^{15}$~GeV down to $m$.
This curve therefore rises as $f_0$, while the other two continue to rise together as $f_0^2$.
At $100$~MHz, for example, the two higher values of $T_{\rm max}$ give the same temperature at horizon entry, $T\simeq3.8\times10^{15}$~GeV. The contribution from collisions between this temperature and $10^{15}$~GeV accounts for the separation from the first curve.
The same change of slope occurs at $265$~MHz for $T_{\rm max}=10^{16}$~GeV and at $2.65$~GHz for $T_{\rm max}=10^{17}$~GeV.
From $2.65$~GHz up to the common soft cutoff at $28.3$~GHz, all three curves are parallel, with normalisations proportional to $T_{\rm max}-m$.

The same two powers of frequency follow from eq.~(4.15) of Drewes et al.~\cite{Drewes} for fixed renormalisable couplings when both frequency ranges lie in the relativistic Boltzmann regime.

By the time of big bang nucleosynthesis (BBN), all the modes in figure~\ref{fig:spectrum} were inside the Hubble radius. We can therefore express their contribution to the radiation density as an equivalent number of extra neutrino species~\cite{GJLZ,Thermometer,Yeh22}
\begin{equation}
 \Delta N_{\rm eff}^{\rm GW}
 =\frac87\left(\frac{11}{4}\right)^{4/3}
 \frac{\rho_{\rm GW,0}}{\rho_{\gamma,0}}
 =\frac{1}{5.616\times10^{-6}}
 \int_{f_{\rm b}m/T_{\rm max}}^{f_{\rm cut}}
 d\ln f_0\,h_0^2\Omega_{\rm GW,0}(f_0).
 \label{eq:neff}
\end{equation}
Here $\rho_{\gamma,0}$ is the photon energy density today, with $h_0^2\Omega_{\gamma,0}=2.473\times10^{-5}$. The factor $(11/4)^{4/3}$ accounts for photon heating by electron-positron annihilation.

\begin{figure}[htbp]
\centering
\includegraphics[width=.77\linewidth]{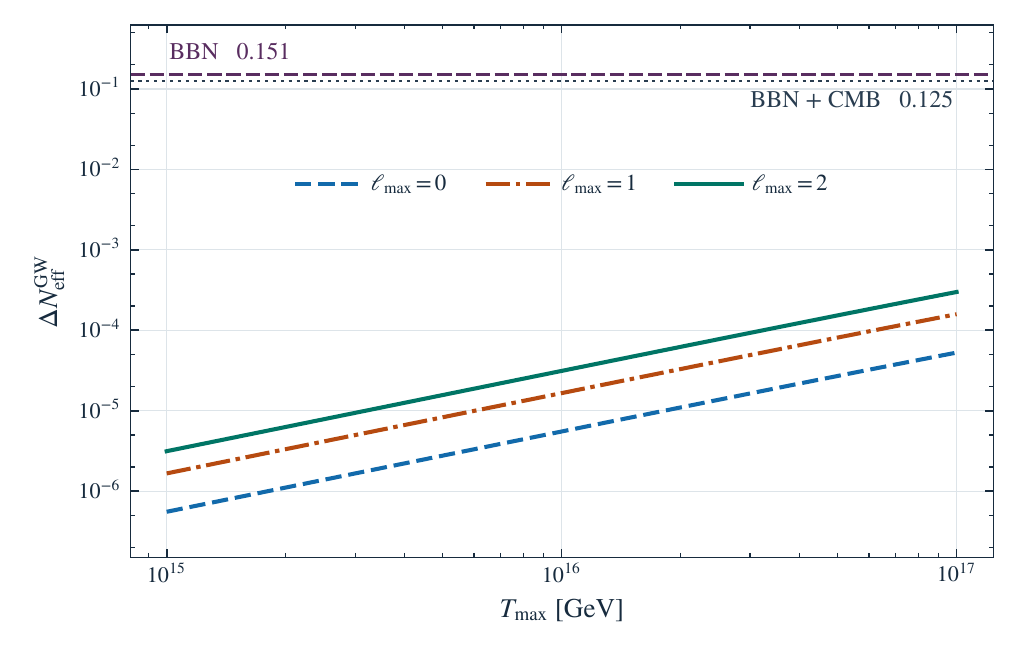}
\caption{Upper estimate of $\Delta N_{\rm eff}^{\rm GW}$ from one elastic channel for $m=10^5$~GeV. From bottom to top, the curves correspond to $\ell_{\rm max}=0,1,2$. The horizontal lines show the one-sided $95.45\%$ upper limits on extra radiation from BBN alone (dashed) and BBN combined with CMB data (dotted)~\cite{Yeh26}.}
\label{fig:neff}
\end{figure}

Although the spectra in figure~\ref{fig:spectrum} coincide over many decades in frequency, most of the energy comes from the region where they differ. Between $f_{\rm b}$ and $f_{\rm cut}$, the factor of $f_0$ in eq.~\eqref{eq:result} cancels the $1/f_0$ in $d\ln f_0$. Equal intervals in frequency then contribute equally to eq.~\eqref{eq:neff}. About half the energy in each example comes from $f_{\rm cut}/2<f_0<f_{\rm cut}$. Even at $T_{\rm max}=10^{17}$~GeV, imposing the horizon condition reduces the integral by only $4.7\%$.

Figure~\ref{fig:neff} shows the result of integrating the estimated upper envelope. Since $f_{\rm b}$ is small compared with $f_{\rm cut}$ over the range shown, the result grows nearly linearly with $T_{\rm max}$. At fixed $T_{\rm max}$, the three curves differ only by the coefficients $C_{\ell_{\rm max}}$ in eq.~\eqref{eq:C}. For $\ell_{\rm max}=2$, we obtain $3.1\times10^{-6}$, $3.1\times10^{-5}$ and $3.0\times10^{-4}$ for $T_{\rm max}=10^{15},10^{16}$ and $10^{17}$~GeV, respectively. The largest of these values is comparable to the quoted theoretical uncertainty in the SM prediction $N_{\rm eff}=3.0440\pm0.0002$~\cite{Bennett,DrewesNeff}. It is, however, well below the limits of $0.151$ from BBN alone and $0.125$ from BBN and cosmic microwave background (CMB) data combined (table~2 of Ref.~\cite{Yeh26}).

The largest value in figure~\ref{fig:neff} is two orders of magnitude below the CMB-S4 design sensitivity of $\sigma(N_{\rm eff})\simeq0.03$. This sensitivity corresponds to a projected limit $\Delta N_{\rm eff}<0.06$ at $95\%$ confidence~\cite{CMBS4}.

While the BBN and CMB data constrain the integral in eq.~\eqref{eq:neff}, the direct searches probe the spectrum itself. Refs.~\cite{UHF21,UHF25} review cosmological sources of ultra-high-frequency GWs and prospects for their detection. Proposed searches in the MHz to GHz range of figure~\ref{fig:spectrum}(b) use the resonant cavities of ADMX and HAYSTAC~\cite{BerlinCavity} and FLASH~\cite{FLASH}. The GravNet design study considers a cavity at $150$~MHz in the FLASH magnet and spherical cavities with resonances near $3$~GHz~\cite{GravNet}. At $3$~GHz, for $T_{\rm max}=10^{17}$~GeV and $\ell_{\rm max}=2$, eq.~\eqref{eq:result} gives $h_0^2\Omega_{\rm GW,0}^{\rm max}\simeq1.9\times10^{-10}$. Detecting such a background would require much greater sensitivity~\cite{BerlinCavity,GattiCavity}.

We note in passing that Drewes et al.~\cite{Drewes} address a related question. They maximise the thermal production rate by varying the mean particle width and find the maximum near the transition between the hydrodynamic and Boltzmann regimes. We work in the Boltzmann regime and maximise the radiation from an individual collision over the elastic partial wave amplitudes bounded by $S$-matrix unitarity. 

\section{Summary}
\label{sec:summary}
Over the last decade, there has been a significant progress in the computation of the cosmic gravitational wave background emitted by the standard model plasma. While the expected CGWB signal is below the current sensitivities from the measurement of the $N_{\rm eff}$ parameter, there are hopes for improved future measurements, as well as planned searches of such high frequency GW's using microwave resonant cavity based experiments. Any new degree of freedom beyond the SM that is present in the early Universe bath will also contribute additively to the CGWB signal. In this paper, we addressed the question of whether we can obtain a model-independent upper bound on such a CGWB contribution, in some universal domain that is independent of the details of the hard scattering microphysics. The answer seems to be in the positive, thanks to the application of the universal leading soft graviton theorem by Weinberg, in conjunction with the general upper bound on the corresponding hard process $S$-matrix elements from partial wave unitarity. Taking an example of high energy elastic scattering between a scalar particle pair, we apply this bound to estimate the upper envelope of its soft contribution to the CGWB, along with its spectral features and implications for the so-called $N_{\rm eff}$ parameter.

Our estimate treats the collisions as independent in the Boltzmann regime, with an upper bound on the contributing partial waves $\ell_{\rm max}$ from expected Debye screening in a thermal plasma. As a soft cut-off for the radiated gravitons, we adopt Weinberg's practical upper limit of half the maximum possible energy of a graviton emitted from a two-body elastic hard scattering, adopted to the relativistic regime in a plasma. With this, we find an upper cutoff GW frequency of $28.3$~GHz today, upto which the soft theorem approach may be applicable. 
Beyond this frequency, up to the peak near $80$~GHz found for the SM plasma, the leading soft theorem alone is insufficient, and one needs the microscopic details of the hard interactions. To estimate the resulting radiation density, we take $\ell_{\rm max}=2$, assuming the expected Debye screening mentioned above. As the maximum temperature of the radiation era, $T_{\rm max}$, increases from $10^{15}$ to $10^{17}$~GeV, our upper estimate of $\Delta N_{\rm eff}^{\rm GW}$ rises from $3.1\times10^{-6}$ to $3.0\times10^{-4}$.
The latter is well below the bound from big bang nucleosynthesis, but comparable to the quoted theoretical uncertainty of $2\times10^{-4}$ in the SM prediction for $N_{\rm eff}$. The spectrum underlying this estimate follows a broken power law away from its low-frequency region.
The GW energy density per logarithmic interval in the present frequency $f_0$ rises as $f_0^2$ up to a break at $f_{\rm b}$ and as $f_0$ thereafter up to the soft cutoff.
Since we include only modes inside the Hubble radius at emission,  $f_{\rm b}$ is the present frequency of the mode that entered the Hubble radius at $T_{\rm max}$.
As $T_{\rm max}$ increases over the range quoted above, $f_{\rm b}$ rises from $26.5$~MHz to $2.65$~GHz. It is expected that this upper envelope of the CGWB following from general principles will not only set a benchmark for contributions from new degrees of freedom that may be used in experimental sensitivity studies, but also act as a theoretical consistency check for more detailed complete computations of graviton emission in hard scattering processes. 

\section*{Acknowledgements}
We would like to thank Biswajit Sahoo for useful discussions.

\end{document}